# Compact Self-Collimated Proton Sources from Double-Layer Plasma Driven by Multi-Petawatt Laser

Chengyu Qin,[1] Hui Zhang,[1, *] Yingzi Dai,[2] Lue Wang,[2] Bowen Zhang,[2] Lianghong Yu,[1] Yanqi Liu,[1] Xingyan Liu,[1] Dirui Xu,[1] Bingnan Shi,[3] Zongxin Zhang,[1] Cheng Wang,[1] Yi Xu,[1] Xiaoyan Liang,[1] Yuxin Leng,[1] Baifei Shen,[4] Liangliang Ji,[1,†] and Ruxin Li[1,3,5,‡]

[1]*State Key Laboratory of Ultra-intense Laser Science and Technology, Shanghai Institute of Optics and Fine Mechanics (SIOM), Chinese Academy of Sciences, Shanghai, China*

[2]*Center of Materials Science and Optoelectronics Engineering, University of Chinese Academy of Sciences, Beijing, China*

[3]*Zhangjiang Laboratory, Shanghai, China*

[4]*Department of Physics, Shanghai Normal University, Shanghai, China*

[5]*School of Physical Science and Technology, ShanghaiTech University, Shanghai, China*

Corresponding authors:

* Email: zhanghui1989@siom.ac.cn

† E-mail: jill@siom.ac.cn

‡ E-mail: ruxinli@mail.siom.ac.cn

202612

# Abstract

Laser-driven collimated proton acceleration is attracting growing interest for compact proton accelerators, yet simple and efficient generation of highly collimated, high-energy proton beams remains a long-standing challenge. Here, by irradiating a double-layer target consisting of a 10s μm near-critical-density plasma backed by a 100 nm solid-density foil with a femtosecond petawatt laser, we directly produce an energy-selected collimated proton source with a half-divergence angle as low as 0.85°, corresponding to an estimated transverse normalized emittance of ~0.008 mm mrad. The collimated beam reaches up to 40 MeV with a total charge of 2.2 nC. Multidimensional kinetic simulations and theoretical calculations confirm that the relativistic electron beam confines protons primarily via the radial electric field of the transition radiation, which reaches 9 TV $m^{-1}$ and enables ultracompact collimated proton acceleration within 10 μm. Precise matching between the initial proton positions and the spatiotemporal distribution and magnitude of the rear-surface field is key to achieving adaptive optimal collimation. These findings not only fully reveal the mechanism underlying transition-radiation-mediated collimated proton acceleration, but also establish a solid foundation for future low-cost, compact laser proton accelerators.

The interaction of super-intense lasers with plasma is creating an appealing pathway for compact proton accelerators. Laser-driven proton sources commonly offer low emittance, ultra-short duration and high current, thereby offering significant value for advancing both fundamental and applied research applications, including probing high-energy density states [1,2], radiation oncology [3,4], fast ignition fusion [5], nuclear physics [6,7] and materials science [8]. Laser proton beams are primarily generated via mechanisms such as target rear normal sheath acceleration (TNSA) [9-11], radiation pressure acceleration (RPA) [12-14], and some hybrid processes [15-18]. They commonly possess large divergence angle (10s degrees), which severely restricts their application potential due to the rapid increase in beam size and reduction of particle flux with distance from the source.

Achieving highly collimated proton beams is crucial for long-distance transport and efficient focusing. Transporting and focusing protons onto a sample has traditionally required bulky (meter-scale) and expensive magnetic systems [3,19]. More compact approaches (centimeter-scale), such as magnetic self-guiding of the proton beam in water sheet target [20], specially designed hemisphere targets with a hollow cone region [21,22], and transport modulation of the TNSA protons using micro plasma lenses [23,24] or helical coils [25,26], can significantly reduce the divergence angle to well below 10°. Nevertheless, directly producing collimated proton beams without external focusing elements remains a central challenge in laser-driven ion acceleration.

Upon piercing a near-critical-density (NCD) plasma, the laser pulse can directly drive a collimated and high-energy proton beam at the plasma-vacuum interface. At this interface, a strong azimuthal vortex magnetic field is present, driven by either the direct laser acceleration (DLA) electron beam [27,28] or vortex currents [29,30]. This field redistributes the electrons and thereby modulates the charge separation field (CSF) both transversely and longitudinally [29,31,32]. Its rapid temporal variation simultaneously induces a longitudinal electric field [33]. Acting in concert on the proton-filament front, these effects generate a collimated proton beam reaching GeV energies [31,33]. In the typical magnetic vortex acceleration (MVA) [34], a large-scale density down-ramp is additionally required to enhance the localized magnetic field induced by the low-energy electrons, so gas targets ($n_\mathrm{e} \ll n_\mathrm{c}$, where $n_\mathrm{c} = m_\mathrm{e}\omega^2/4\pi e^2$ is the critical density, $m_\mathrm{e}$, $e$ and $\omega$ are the electron mass, electron charge and laser frequency, respectively) are commonly employed in such collimated ion acceleration studies[35-37]. Although attractive, this scheme imposes stringent requirements on the laser-plasma conditions. To the best of our knowledge, no consensus has yet been reached on a successful experimental demonstration[38,39].

In this work, we demonstrate compact self-collimated proton acceleration mediated by a transition radiation field (TRF), operating in a regime different from MVA. By irradiating ultrathin NCD carbon nanotube foams (CNFs) with femtosecond laser pulses under conditions of no laser penetration, we produce collimated protons spanning 16–41 MeV, with a minimum divergence of 1.4° and an estimated normalized transverse emittance of 0.008 mm mrad. The collimated component accounts for ~10% of the proton flux. Simulations and theoretical calculations indicate that the escaped DLA electron beam governs proton collimation and acceleration primarily via the TRF. In the early acceleration stage, the TRF features a transverse electric field (TEF) peak up to ~8.9 TV $m^{-1}$ and markedly suppresses proton divergence, whereas the expanding CSF aggravates divergence in the late stage. Particle tracking of the beam dynamics demonstrates that optimal collimation relies on the precise spatiotemporal alignment between the initial proton locations and the evolving fields.

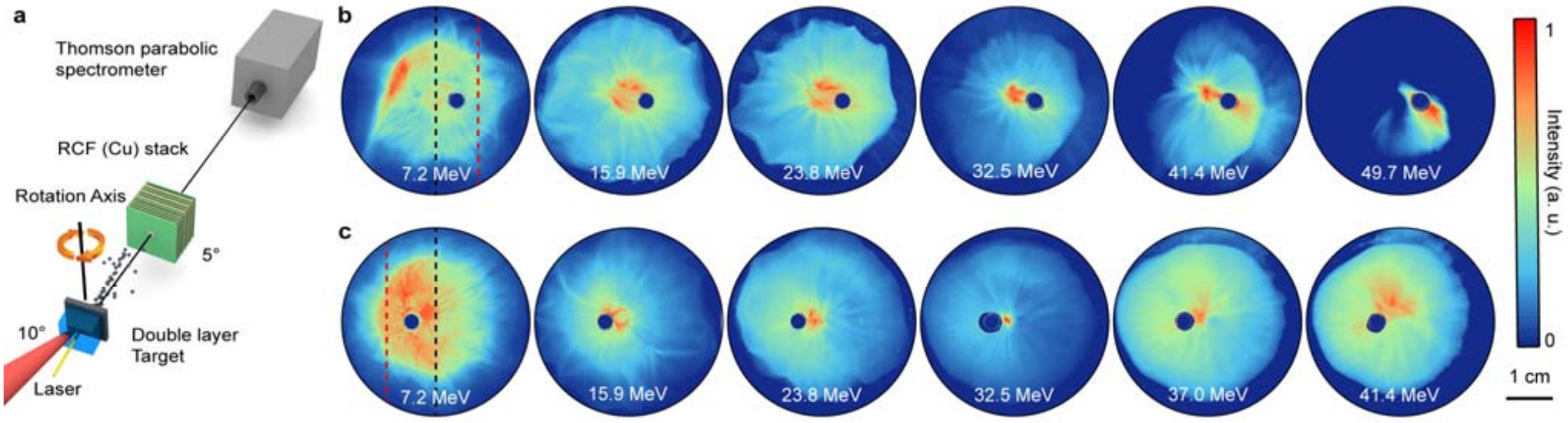

**Fig. 1** (**a**) Schematic of the experiment. A laser pulse irradiates the target with an incident angle of 10°. Proton diagnostics are positioned at 5° from the target normal. Two configurations are employed: Case 1, laser incidence 10° left of target normal, intensity $4.8×10^{21}$ W $cm^{-2}$ (OAP, $f/2$), with the RCF stack at 5.1 cm behind the target; Case 2, target and the diagnostics are rotated by 20° and 10°, respectively, along the directions indicated by the red arrow. Laser intensity of $3.9×10^{21}$ W $cm^{-2}$ (OAP, $f/4$), with the stack at 6.2 cm. Energy-dependent proton profiles of Case 1 **(b)** and Case 2 **(c)**. To illustrate the proton distribution clearly, the dose on each RCF sheet is normalized independently. The black and red dot lines mark the normal and laser directions, respectively.

The experiments were conducted on the Shanghai Superintense Ultrafast Laser Facility (SULF) [40]. As shown in Fig. 1(a), the laser pulse was directed onto the target surface at a fixed incident angle of 10°. The proton spatial distribution was measured with a radiochromic film (RCF) stack combined with Cu filters, which was tilted 5° relative to the target normal. Following that a Thomson parabola spectrometer (TPS) was positioned at 90 cm downstream of the target to record the proton energy spectrum. Two experimental configurations were considered, in Case 1, the laser was incident from the left of the target normal and focused by an *f*/2 off-axis parabolic (OAP) mirror, yielding an intensity of $\sim 4.8\times10^{21}$ W $cm^{-2}$. The front surface of the RCF stack was located 5.1 cm downstream of the target. In Case 2, the laser was incident from the right of the target normal and focused by an *f*/4 OAP, reaching an intensity of $\sim 3.9\times10^{21}$ W $cm^{-2}$, this arrangement corresponds to rotations of the target and diagnostics by 20° and 10°, respectively, along the red arrow. The RCF stack was moved farther to 6.2 cm from the target. The temporal contrast of lasers without PM was measured to be $10^{-11}$ ($10^{-8}$) at 100ps (10ps) prior to the main pulse using a high-dynamics third-order autocorrelator.

CNF slabs and $Si_3N_4$ films are chosen as the composite targets. CNF is a low-density foam material composed of randomly stacked hollow nanotubes with diameters of only ~10s nm. It is widely employed in studies of ion acceleration [41-43] and X-ray radiation [44,45] due to the advantages in providing large-charged DLA electron beam. According to $W \propto Q^2 \ln(\gamma)$, where $W$ and Q are transition radiation energy and electron beam charge, respectively [46], this DLA electron source is well suited for driving transition radiation. Here, the CNF density is $6.9 \pm 0.5$ mg $cm^{-3}$, corresponding to an electron density of $\sim 1.1 \pm 0.08\ n_c$ upon full ionization, about 10s times higher than the gas densities employed in previous MVA-like experiments [35,36]. CNFs with thickness of 25 μm are grown on 100 nm $Si_3N_4$ substrates to ensure mechanical robustness. The high-density planar substrate blocks laser transmission, and its step-like density profile provides a robust source of intense transition radiation.

The spatial distribution of the protons with different energies is characterized by deploying a stack of dosimetrically calibrated RCF. As shown in Fig. 1(b) (Case1), the full beam propagates primarily along the target normal direction, which is similar with the TNSA process. Notably, for energies above 7.2 MeV, collimated beamlets emerge near the normal axis, superimposed on the broad proton profile. These beamlets exhibit a dose at least 4 times the background and are surrounded by irregular radial streaks (also shown in Fig. 2(a)), the latter is a direct imprint of protons converging centripetally during acceleration. Protons in the high-energy region (49.7 MeV) are deflected toward the laser direction, which is attributed to the target deformation [47] or RPA effects [13,48], here, our focus is on the collimated component. The collimation phenomenon is most pronounced at intermediate energies (15.9–41.4 MeV), weakening near the spectral cutoff and at lower energies. And the collimation of 32.5–41.4 MeV protons is significantly better than that of 15.9–23.8 MeV protons. This indicates a degree of energy selectivity.

To verify the alignment between the beamlet direction and target normal, we rotated the target and diagnostics by 20° and 10°, respectively, along the red arrow in Fig. 1(a). The results of Case 2 are shown in Fig. 1(c), both the beamlets and the global profiles point to the normal direction. This implies that the collimated proton acceleration is strongly influenced by the TNSA–like field. In this configuration, the RCF stack was moved to a further place, increasing the overall profile size. However, more collimated beamlets are observed, covering the intermediate energy range of 15.9–37.0 MeV. The minimum divergence angle reduces to 1.7±0.3° (32.5 MeV), where the angle is calculated from the full width at half maximum (FWHM) of the dose distribution, and the error bar is given by the maximum and minimum values at the FWHM. The simulations give the collimated proton source radius $r \sim 2$ μm, so that the estimated transverse normalized emittance $\varepsilon_{\mathrm{n}} \sim 0.008$ mm mrad ($\varepsilon_{\mathrm{n}} \simeq \beta_p r \theta_{\mathrm{p}}$, with $\beta_p = v_{\mathrm{p}}/\mathrm{c}$ is normalized proton velocity and $\theta_{\mathrm{p}} = 0.85°$ proton beam half angle), significantly lower than the RF accelerators such as the injection of Super Proton Synchrotron (3.5 mm mrad) in CERN [49]. Furthermore, the 15.9 MeV proton beamlet exhibits a ring-like structure with a diameter of approximately 4 mm.

Figure 2(b) presents representative proton spectra from the two cases shown in Figs 1(b–c), as measured by both the TPS and the RCF stack. The TPS measured the proton spectrum per unit solid angle between the target normal and the laser direction, a region in close proximity to the collimated proton beamlets. The proton spectra exhibit two-temperature features, with higher temperatures in the region above approximately 40 MeV. Further deconvolution analysis reveals that the spectrum of the beamlets themselves follows an approximately exponential decay, an obvious characteristic of TNSA. The proportion of collimated part in the entire profile is about (11.9±2.4) % (considered energies cover 15.9-37.0 MeV in the two cases), the charge of collimated protons is as high as 2.2±0.4 nC. This ultrafast, high-flux, collimated beam is advantageous for FLASH-effect study in cancer therapy (requires dose rates >40 Gy $s^{-1}$) [3] and holds potential for fast ignition fusion, which requires 10s MeV proton beams with good focusability [5].

We further plot the divergence angle versus energy of the beamlets in Fig. 2(c). Well-collimated proton beams cover the energy range from 15.9 to 41.4 MeV. Overall, the divergence shows a gradual decrease down to a minimum, followed immediately by a rebound. The optimal collimation energy is approximately 32.5 MeV. These specific protons should satisfy a certain matching condition with the complex fields behind the target, any deviation from this matching condition will degrade collimation. Such matching is generally spatial and temporal in nature, for proton acceleration over ultrashort distances (10s μm), the associated scales are on the order of micrometres or femtoseconds. For comparison, several representative laser-driven collimated proton sources are also discussed in Supplementary Material. Here, the chemically prepared CNF target offers advantages in batch fabrication and high-repetition-rate operation. Notably, this scheme requires no auxiliary external hardware and exploits a distinct physical mechanism.

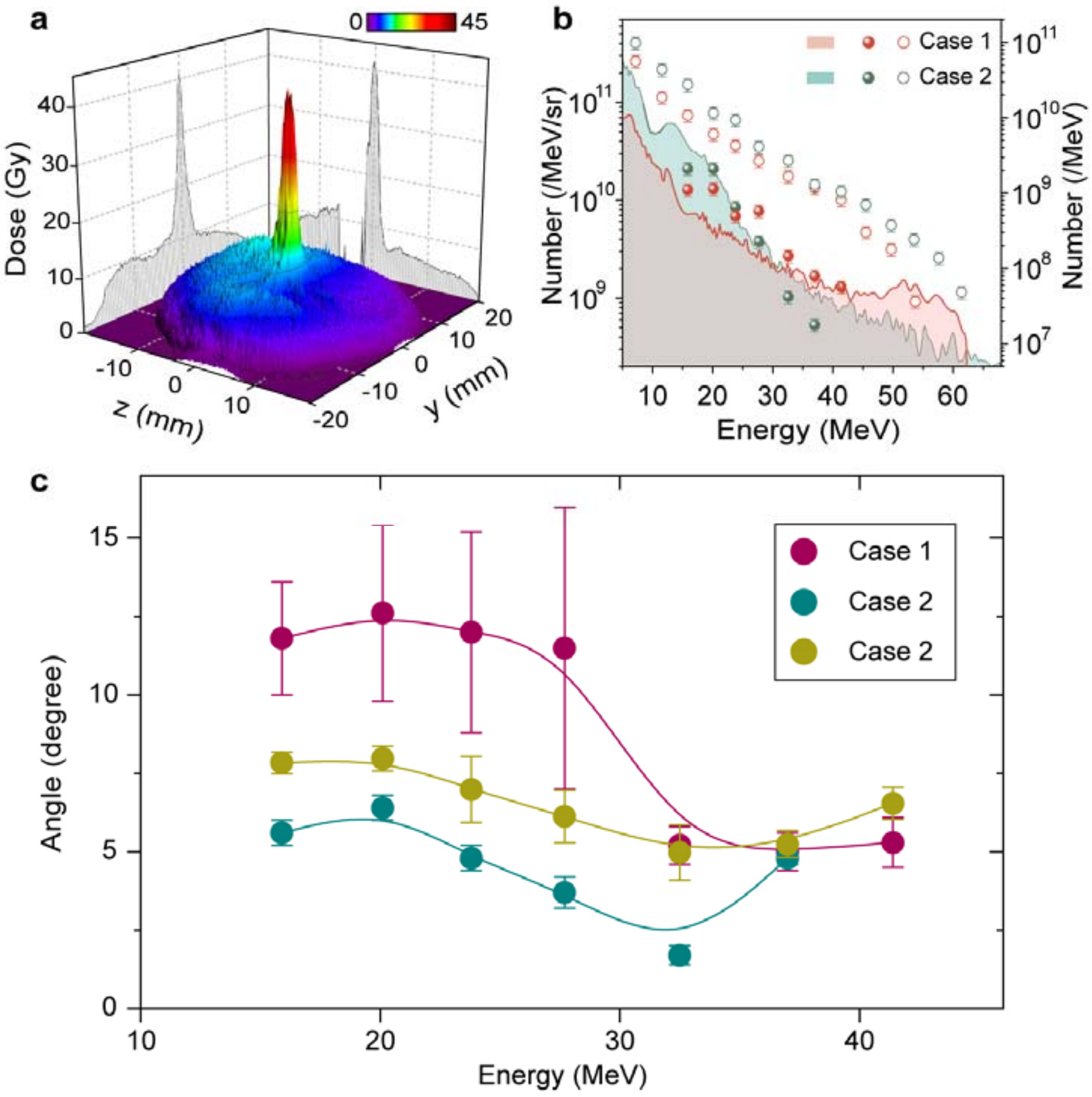

**Fig. 2 (a)** Typical 3D dose distribution of protons with energy of 32.5 MeV in Fig. 1(c). **(b)** Proton spectra measured by the TPS (lines, left axis) and RCF (dots, right axis). Solid and open circles represent the energy spectra of the collimated beamlet and full beam, respectively. The error originates from the RCF calibration error. **(c)** Divergence angle of collimated protons as a function of energy. The error bar is given by the maximum and minimum values at the FWHM. The red and green in all panels correspond to the results in Fig. 1(b) and (c), respectively.

Although the overall beam propagates along the target normal similar to TNSA, the TNSA sheath field strongly defocuses protons and cannot account for the observed collimation. Previous work has demonstrated that the TRF near the target rear surface is strong enough to accelerate protons [50]. According to transition radiation theory and experiments [51,52], in the ideal case, transition radiation is radially polarized wave with both transverse and longitudinal electric fields (See the Supplementary Material). The TRF therefore provide a natural transverse collimation electric field during acceleration.

To understand the physics, we performed 3D Particle-In-Cell (PIC) simulations using the EPOCH code [53]. The simulation box size is $x \times y \times z = 50 \times 14 \times 14\ \mu m^3$ with cell size of $20 \times 35 \times 35\ nm^3$. A 30-fs *p*-polarized Gaussian laser pulse is incident vertically from the left boundary with intensity of $4.6 \times 10^{21}$ W $cm^{-2}$. The target is composed of carbon foam, silicon substrate and CH pollution with thickness of 25 μm, 0.25 μm and 0.25 μm, respectively. And their electron densities are 1.1 $n_c$, 230 $n_c$ and 10 $n_c$, respectively. The foam can be treated as a uniform plasma. The front surface of substrate is placed at $x = 30$ μm. The target is fully ionized electrically neutral. The particle per cell for $C^{6+}$ (foam), $Si^{14+}$, $C^{6+}$ (substrate), proton and electron are 8, 27, 27, 32 and 16 respectively.

Figure 3 presents the main simulation results. First, we give an overview of the rear-surface TEF, attributing the TEF behind the target to the combined contributions of the TRF and CSF. A comparison of Figs. 3(d–f) and 3(g–i) show that the TEF is closely correlated with the electron distribution. When the high-charge relativistic DLA electrons escape, they drive a strong TRF and give rise to an inward-focusing TEF, with $E_y$ up to ~8.9 TV $m^{-1}$ (t = 160 fs). As these electrons continue to diffuse, this field decays rapidly and vanishes synchronously with the energetic DLA electrons (t = 240 fs). In contrast, the lower-energy electrons confined by the sheath field mainly produce an expanding field via charge separation (the CSF contribution), analogous to TNSA, which pushes protons outward radially. By t = 200 fs, the CSF contribution is already substantial, and the two field components are fully separated spatially.

Figures 3(g–i) also show the evolution of the transverse divergence-angle distribution of protons. The laser irradiates the substrate at ~ 140 fs. At the early acceleration stage (t = 160 fs), most protons within the central region ($|y| < 3$ μm) are mainly focused by the transverse TRF and therefore possess transverse angles directed toward the central axis ($y = 0$) (Fig. 3(g)). This region is comparable in extent

to the laser interaction area, where the transition radiation is predominantly emitted. After the TRF rapidly sweeps across the proton layer, the inner protons start to diverge under the expanding CSF (Fig. 3(h)). Over the subsequent 40 fs, the Coulomb expansion gradually reaches the proton front (Fig. 3(i)), and the majority of protons diverge away from the axis. This accounts for the experimental observations that the collimated protons are peaked along the target normal and that the energy spectrum exhibits an exponential component.

Propagating the protons (t = 250 fs) to the far field at $x$ = 5 cm produces clearly concentrated beam spots (Fig. 3(a)). The collimated component consists of protons within the FWHM, whereas those outside are classified as divergent. The 30 MeV protons are best collimated, lower–energy protons appear not yet fully focused, and higher energy protons exhibit post-focus divergence. These findings agree well with the experimental results.

To clarify why protons of the same energy exhibit either collimation or divergence, we examine the initial $y$–$z$ positions of 30 MeV protons on the target rear surface (Fig. 3(b)). We find that they primarily originate from an annular region with radius $R$ = 0.8–2.0 μm, where $R = \sqrt{y^2 + z^2}$ is the off-axis distance. The collimated component is primarily distributed in the outer edge of this irregular ring (the region enclosed by the dashed line, $R$ ~ 2.0 μm), which is a narrower annular region with a width of only ~200 nm. This points to a highly stringent transverse position-matching condition.

We track two proton groups within the shadow, the inner-edge region ($x$ ~ 30.5 μm, $y$ ~ 1.0 μm, $z$ ~ 0) and outer-edge region ($x$ ~ 30.5 μm, $y$ ~ 2.0 μm, $z$ ~ 0), corresponding to the divergent and collimated protons, respectively. The time evolutions of the electric fields and transverse momenta experienced by the two groups, averaged over each group, are plotted in Figs. 3(j–k). At t ~ 180–190 fs, both the TEF and the transverse momentum of the diverging protons switch from negative to positive (from focusing to defocusing). This process takes nearly 50 fs after the onset of acceleration and roughly corresponds to the stage at which the expanding field gradually becomes dominant. By contrast, the TEF acting on collimated protons starts this transition at t ~ 210–220 fs, it confines the protons for nearly 60 fs, and owing to the larger inward momentum, the onset of $p_y$ divergence is delayed by about 30 fs. Combined with the temporal evolution of the longitudinal accelerating field $E_x$, collimation and acceleration proceed simultaneously throughout the interaction, lasting ~110 fs.

Furthermore, two tracer protons are selected from the two groups, with their initial transverse positions are marked in Fig. 3(b). Figures 3(d–f) show the relative positions of the tracer protons and the TEF at different times. At t = 160 fs, both reside in the $-|\mathbf{E}_y|$ region. At t = 200 fs, the collimated one (orange circle) lies at the boundary between the $-|\mathbf{E}_y|$ and $+|\mathbf{E}_y|$ regions, whereas the diverging one (blue square) is immersed in the $+|\mathbf{E}_y|$ region. When acceleration is essentially complete, they are almost entirely within the $+|\mathbf{E}_y|$ region (t = 240 fs).

Overall, protons distributed along the inner edge are affected earlier by the expanding CSF, whereas the outer–edge protons behave oppositely. A tiny difference in initial transverse position causes them to experience different degrees of focusing and defocusing within an extremely short time (~110 fs) and over an extremely short distance (~8 μm), a behavior underpinned by a rapidly varying TEF with a strength of up to 9 TV $m^{-1}$. The divergence–collimation difference for other energies can likewise be explained by the spatiotemporal matching between the particles and the fields (See Supplementary Material).

The energy selectivity of collimation can be further elucidated from the phase space (Fig. 3(c)) and particle trajectories (Supplementary Material and inset of Fig. 3(i)). The phase space shows that ~30 MeV protons are best collimated, mostly within ±0.6°, whereas energies on either side diverge more strongly. Consistent with experimental observations, the dynamics exhibit slow collimation followed by rapid divergence. 20 MeV protons yield the ring-like distribution observed in experiments (15.9 MeV in Fig. 1(c)). The protons forming this ring originate from a larger $R$ = 2.6–3.0 μm, the edge of the transition radiation emission source, where the weaker TRF-TEF (~1 TV $m^{-1}$) fails to hold appreciable focusing. Conversely, for 40 MeV protons, they reside in a region with more complex evolution of the electric field (in both polarity and strength). Overfocusing drives the trajectories across the central axis, such that the initially collimated region develops larger divergence angles, producing a blurred far field (>37 MeV in Fig. 1(c) and 40 MeV in Fig. 3(a)). The trajectories also show that protons within the transition-radiation emission region all experience focusing to varying degrees. Fundamentally, the longitudinal electric field determines the final energy, and the energy selection still stems from the precise spatiotemporal matching between the transverse position and the TRF and CSF.

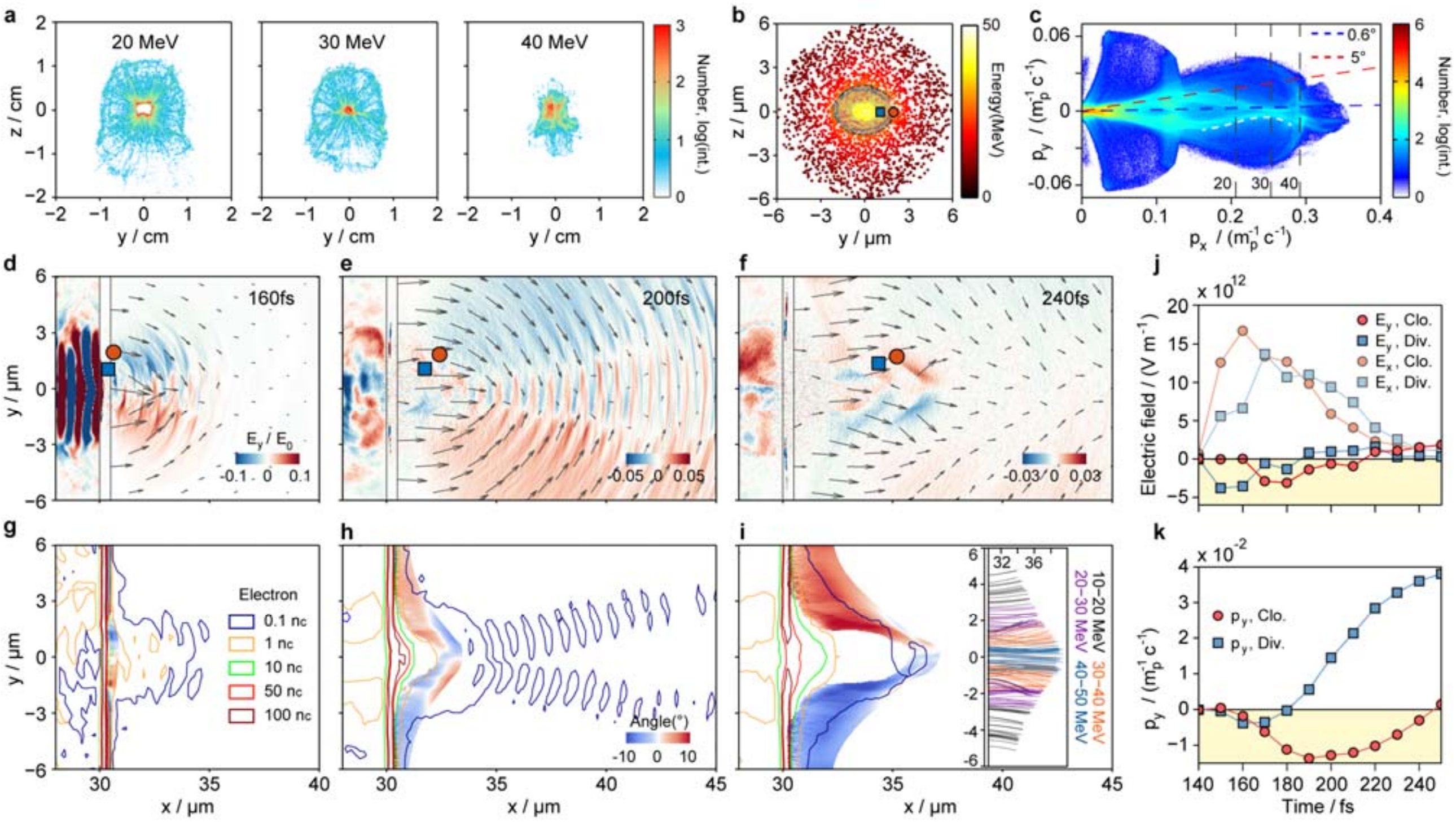

**Fig. 3 (a)** Far-field proton distributions at $x$ = 5 cm, with an energy selection window of ±0.5 MeV. The three selected energies are representative of the low-, mid-, and high-energy regions. **(b)** Initial y–z positions at the target rear surface of protons accelerated to different energies. Shaded region marks 30 MeV protons, dashed outline highlights the collimated component. **(c)** Proton distribution in $p_x$-$p_y$ phase space at t = 250 fs. **(d–f)** Distribution evolution of $E_y/E_0$ in $x$–$y$ plane ($z$=0), where $E_0 \sim 1.9 \times 10^{14}$ V $m^{-1}$ is the laser field strength. The arrows represent the field directions, their length denotes relative magnitude at the same time, the scaling is nonlinear. **(g–i)** Also the evolution of proton transverse angle $\theta_p$ and electron density, with $\theta_p = \arctan(p_y / p_x)$. Inset in (i) shows the trajectories of protons ($x$~30.5 μm, |y|<5 μm, |z|<0.05 μm). Average transverse and longitudinal electric field **(j)** and transverse momentum **(k)** of the tracked protons. The orange circles and blue squares in **(b)** and **(d–f)** denote representative particles of collimated and divergent protons at 30 MeV, respectively.

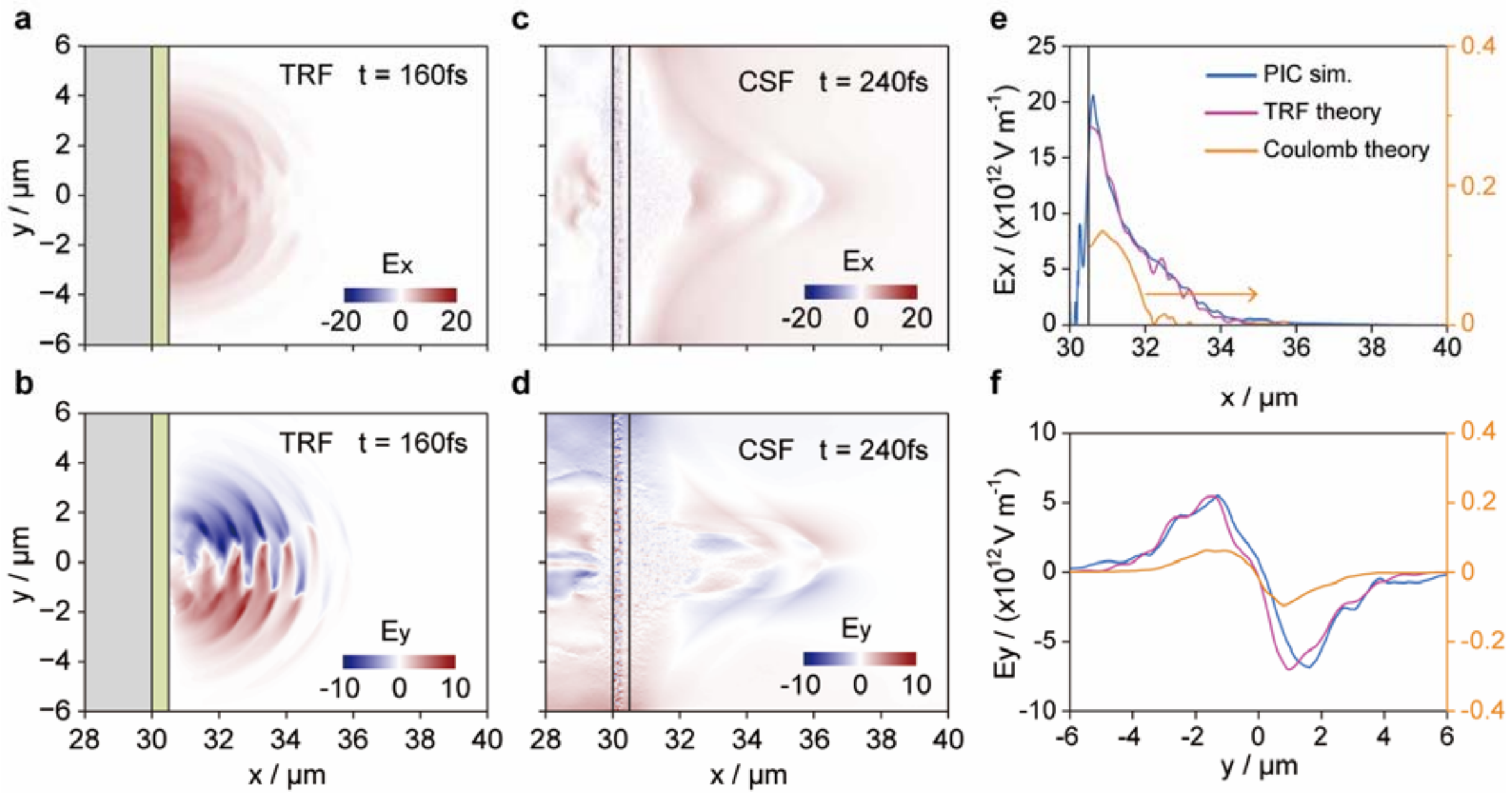

**Fig. 4 (a)** and **(b)** show the longitudinal accelerating field $E_{x,TRF}$ and the transverse focusing field $E_{y,TRF}$ at t = 160 fs, respectively. They are evaluated from transition radiation theory. **(c)** and **(d)** present the field distributions at t = 240 fs obtained by solving Poisson's equation. Panels **(e)** and **(f)** show comparisons of longitudinal and transverse electric fields from PIC simulations and theoretical calculations of TRF and Coulomb fields of escaped DLA electrons (t = 160 fs). The transverse electric field is extracted at $x$ = 32 μm. The vertical solid lines mark the front and rear surfaces of the high-density substrate. All fields are normalized to $10^{12}$ V m$^{-1}$.

Radiation and plasma fields are intertwined in the PIC simulations. To characterize their individual effects on the collimation-acceleration dynamics, additional theoretical calculations are performed. The TRF induced by the escaping electron beam is calculated directly from transition radiation theory, with the emission plane set at the rear surface of the substrate ($x$ = 30.5 μm) and an electron escape energy threshold of 5 MeV. Its amplitude and two-dimensional distribution agree well with the PIC results (Figs. 4(b) and 3(d)), clearly demonstrating that the TRF-TEF focuses the protons. The expanding CSF, driven primarily by non-escaping low-energy electrons and rear-side positive charges, is obtained as a quasistatic solution to Poisson’s equation (Figs. 4(c–d)). This CSF-TEF predominantly defocuses the protons. Their (TRF and CSF) transverse components act in opposition, yet both contribute to longitudinal proton acceleration. Furthermore, the escaping electron beam carries a co-propagating Coulomb field, which is spatially indistinguishable from the light-speed TRF during the immersion phase. As shown in Figs. 4(e–f), calculations at t = 160 fs reveal that this Coulomb field shares the same transverse and longitudinal polarity as the TRF, with its magnitude lower by approximately two orders of magnitude. Comparisons between the total electric field from PIC and the theoretical TRF and Coulomb fields further confirm that the TRF dominates at the early acceleration stage. Details of the calculations are provided behind.

In conclusion, highly collimated proton beams emitted directly from a planar solid surface remain extremely challenging to realize experimentally. Owing to the electromagnetic nature of transition radiation, it can provide a collimating and accelerating electric field that is more controllable over long distances than plasma fields. Terahertz transition radiation has already been widely exploited to tailor electron acceleration. For future relativistic proton acceleration, co-propagation between particles and the TRF enables more efficient energy coupling. This self-adaptive collimation–acceleration scheme may advance the development of future laser-driven proton accelerators or injectors.

## Acknowledgments

The authors thank the staff of the SULF operations team for assistance during the experiment. R.X.L., L.L.J., Y.X.L., X.Y.L., L.H.Y., H.Z. and C.Y.Q. disclose support for the research of this work from the National Natural Science Foundation of China (Grant Nos. 12388102 and 12505279). L.L.J., H.Z., Y.X., C. W. and Z.X.Z. disclose support from the Strategic Priority Research Program of the Chinese Academy of Sciences (Grant No. XDB0890300), the CAS Project for Young Scientists in Basic Research (Grant No. YSBR060), the National Key R&D Program of China (Grant No. 2022YFE0204800) and the National Key R&D Program for Young Scientists (Grant No. 2024YFA1612700).

# Additional Figures

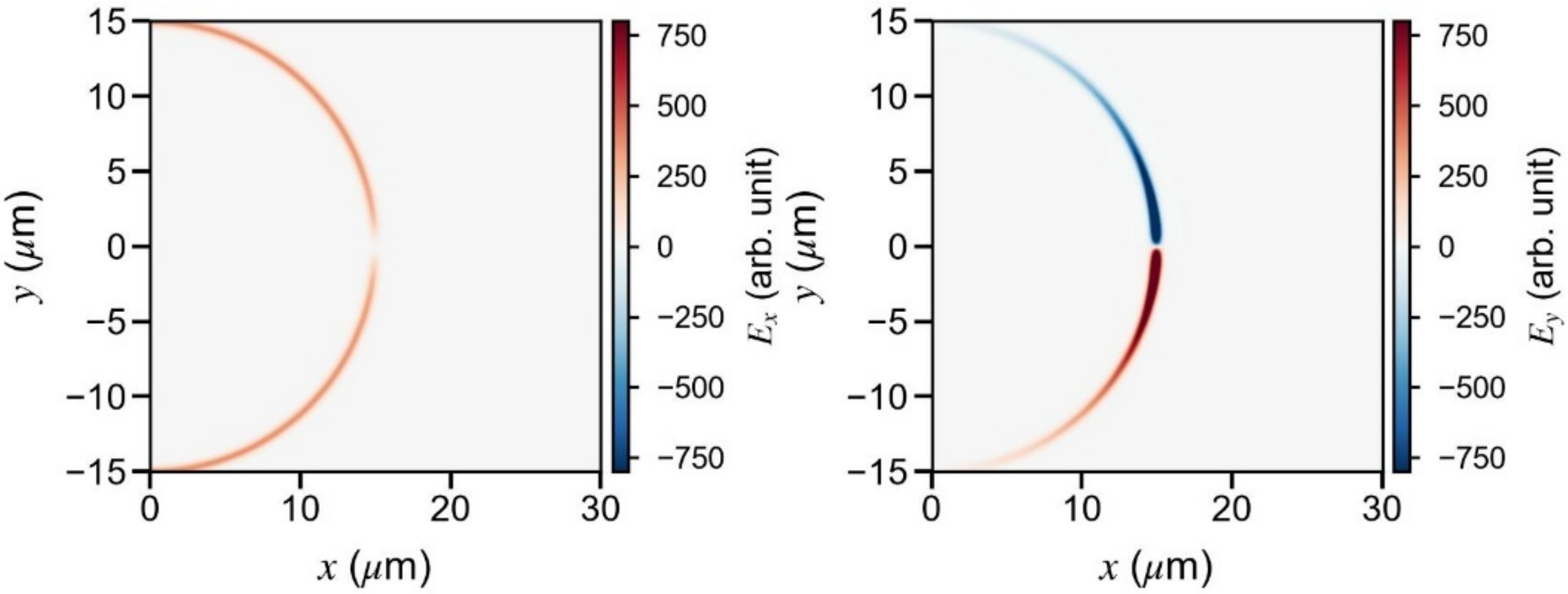

Fig. 5. Longitudinal ($E_x$) and transverse ($E_y$) distributions of the transition radiation field driven by a single electron when it crosses a plasma–vacuum interface. The interface is located at $x = 0$, the electron is normally incident from left to right at $y = 0$ with a typical energy of 5 MeV.

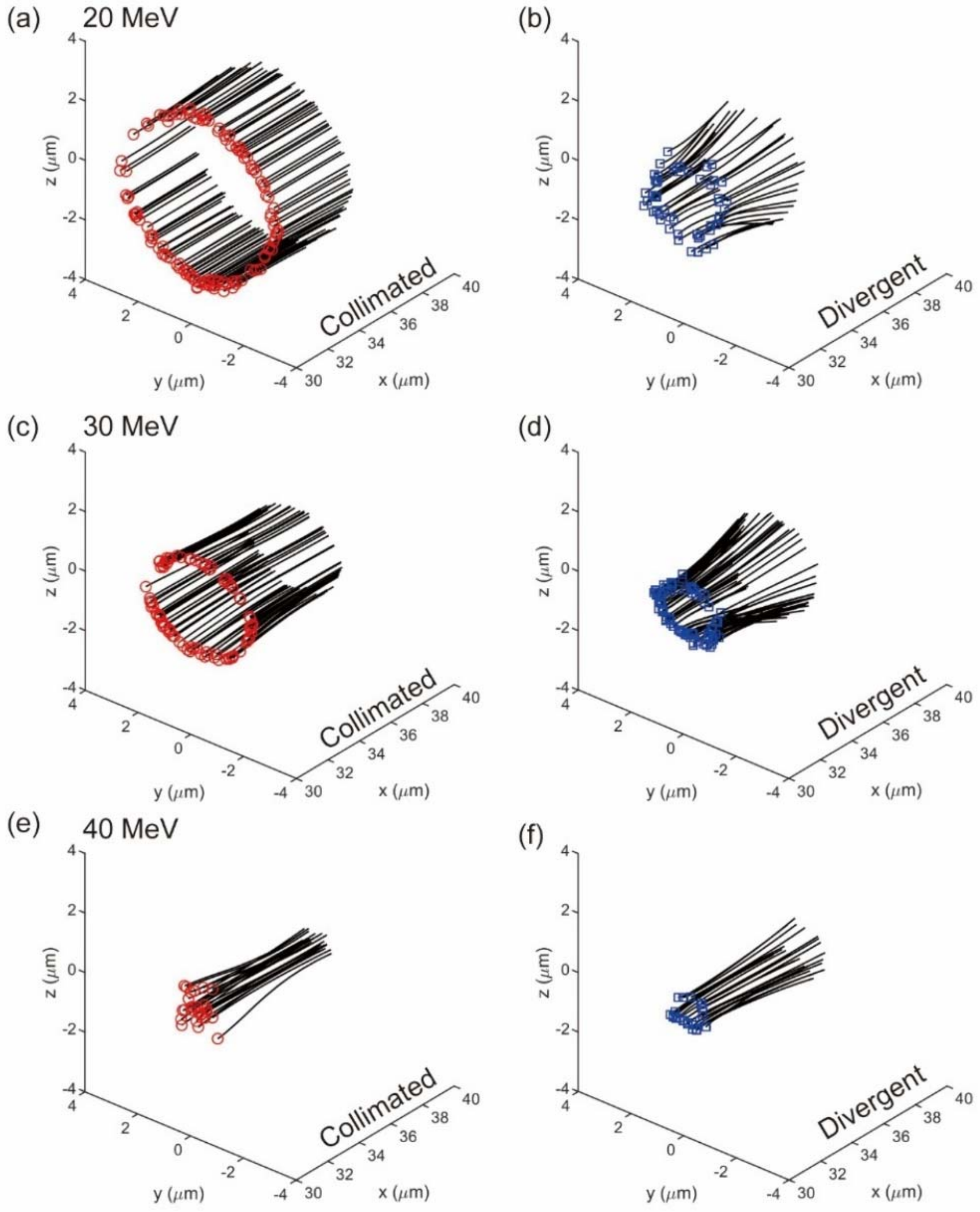

Fig. 6. Proton trajectories for low- (20 MeV, a–b), intermediate- (30 MeV, c–d), and high-energy (40 MeV, e–f) protons. Trajectories are tracked over $t = 140–260$ fs with an energy window of $\pm 0.5$ MeV. Red circles and blue squares mark the initial proton positions on the rear target surface.

# Theoretical calculations

In particle-in-cell (PIC) simulations, electromagnetic waves and plasma fields are inherently mixed and cannot be separated directly. To resolve their individual contributions to the collimated proton acceleration, we evaluate fields produced by particle beams in the post-target region from particle data alone. The total electric field associated with a relativistic DLA electron beam propagating into vacuum is decomposed as [54]

$$\boldsymbol{E} = \boldsymbol{E}_{\text{Cou}} + \boldsymbol{E}_{\text{TRF}}$$

where $\boldsymbol{E}_{\text{Cou}}$ denotes the Coulomb field and $\boldsymbol{E}_{\text{TRF}}$ the transition-radiation field. The Coulomb field travels with the electron beam at the beam velocity $v$, whereas the radiation field propagates at the speed of light $c$. The two components overlap spatially throughout the immersion phase.

For a relativistic electron propagating along the $+\hat{\boldsymbol{x}}$ direction crosses a planar interface between vacuum and a perfect electric conductor, the Coulomb field in Cartesian coordinates takes the form

$$\boldsymbol{E}_{Cou}(\boldsymbol{R}, \Delta t) = \frac{e}{4\pi\varepsilon_0\gamma^2} \left(\frac{\boldsymbol{R} - v\Delta t\hat{\boldsymbol{x}}}{S_-^3} - \frac{\boldsymbol{R} + v\Delta t\hat{\boldsymbol{x}}}{S_+^3}\right) u(c\Delta t - R_{shell})$$

here, $\boldsymbol{R} = (x - x_0)\hat{\boldsymbol{x}} + y\hat{\boldsymbol{y}} + z\hat{\boldsymbol{z}}$ denotes the position vector of the observation point, $x_0$ marks the plasma–vacuum interface, set to 30.5 μm in our simulations. $\Delta t = t - t'$ is the flight time of the electron in vacuum and $t'$ is the exit time from the interface. $S_{\pm} = \sqrt{[(x - x_0) \pm v\Delta t]^2 + \frac{y^2+z^2}{\gamma^2}}$ is the Lorentz-contracted distances of the electron and image charge. $R_{shell} = c\Delta t$ gives the radius of the causal spherical shell, which expands at the speed of light. and $u(c\Delta t - R_{shell})$is the Heaviside step function, restricting the Coulomb field to the interior of this causal sphere.

The radiation field excited by the electron reads

$$\boldsymbol{E}_{TRF}(\boldsymbol{R}, \Delta t) = -\frac{2e}{4\pi\varepsilon_0} \cdot \frac{\beta(r_{\perp}^2\hat{\boldsymbol{x}} - x\boldsymbol{r}_{\perp})}{R^3(1 - \beta^2x^2/R^2)} \cdot \delta(c\Delta t - R_{shell})$$

here, $\boldsymbol{r}_{\perp} = \boldsymbol{R} - x\hat{\boldsymbol{x}}$ is the transverse component of $\boldsymbol{R}$. $\delta(c\Delta t - R_{shell})$ is the Dirac delta function, which sets the propagation boundary for the retarded potential and localizes the radiation field to an infinitesimally thin spherical wave shell.

The field produced by the full electron beam is obtained by superposing the contributions from individual electrons. Owing to reflection by the sheath field, a typical escape energy threshold is approximately 5 MeV. The TRF excited at t = 160 fs by electrons with energies above this threshold is shown in Figs. 4(a–b), with transverse and longitudinal electric field amplitudes reaching 9 TV $m^{-1}$ and 20 TV $m^{-1}$, respectively. The co-propagating Coulomb field carried by the electron beam shares the same polarity as the TRF, its transverse component therefore also acts to focus protons, but its amplitude is only 0.1 TV $m^{-1}$, nearly two orders of magnitude lower than that of the TRF-TEF.

We next characterise the CSF by solving the Poisson equation to evaluate its influence on proton collimation. The relativistic DLA electron beam sweeps across the proton layer at nearly the speed of light, with a pulse duration comparable to that of the laser pulse, and will dominate the early phase of acceleration. At later times, abundant low-energy electrons accumulate in the post-target vacuum, and the CSF grows progressively more prominent. This process resembles the self-similar expansion of a plasma into vacuum [55]. The charge-separation electric field reads

$$\boldsymbol{E}_{CSF}(\boldsymbol{R}) = -\nabla\phi(\boldsymbol{R})$$

where the scalar potential $\phi(\boldsymbol{R})$ is solved efficiently via Fourier transformation

$$\phi(\boldsymbol{R}) = \mathcal{F}^{-1}\{\widetilde{\emptyset}(\boldsymbol{k})\} = \mathcal{F}^{-1}\{\frac{\tilde{\rho}(\boldsymbol{k})}{k^2\varepsilon_0}\}$$

here, $\rho$ denotes the charge density and $\boldsymbol{k}$ the wavevector in Fourier space. We note that the Poisson equation does not incorporate relativistic or retarded-potential effects. Nevertheless, under quasi-static conditions in the near-field region where low-energy electrons expand slowly, the resulting fields agree well with the PIC simulations. To highlight the characteristic signatures of the CSF, we perform the calculation at t = 240 fs after the escape of DLA electrons concludes (Figs. 4(c–d)). The field is seen to both accelerate and defocus the protons, with a defocusing field strength of approximately 2.2 TV $m^{-1}$.